\documentclass[journal,12pt,onecolumn,draftclsnofoot]{IEEEtran}

\usepackage[colorlinks,urlcolor=blue,linkcolor=blue,citecolor=blue]{hyperref}
\expandafter\def\expandafter\UrlBreaks\expandafter{\UrlBreaks\do\/\do\*\do\-\do\~\do\'\do\"\do\-}
\usepackage{amsmath}
\usepackage{amssymb}
\usepackage{graphicx}
\usepackage{booktabs}
\usepackage{array}
\usepackage{tikz}
\usetikzlibrary{arrows.meta,positioning,fit,calc,backgrounds,shapes,decorations.pathmorphing}
\usepackage[mathlines,switch]{lineno}

\graphicspath{{figures/}{pictures/}{images/}{./}}

\definecolor{usdBlue}{RGB}{52,120,199}
\definecolor{usdGreen}{RGB}{52,168,83}
\definecolor{usdOrange}{RGB}{251,188,5}
\definecolor{usdGray}{RGB}{120,144,156}
\definecolor{laneBlue}{RGB}{231,241,251}
\definecolor{laneGreen}{RGB}{233,245,236}
\definecolor{laneGray}{RGB}{244,244,246}
\definecolor{edgeData}{RGB}{40,90,160}
\definecolor{edgeCtrl}{RGB}{25,120,80}
\definecolor{edgeEvt}{RGB}{180,120,20}

\tikzset{
    lane/.style={draw=black!20, rounded corners=3pt, fill=#1, inner sep=8pt},
    comp/.style={draw=black, rounded corners=2pt, thick, fill=white, inner sep=6pt, align=center},
    sys/.style={draw=black, rounded corners=2pt, thick, fill=white, inner sep=6pt, align=center},
    store/.style={draw=black, rounded corners=2pt, thick, fill=white, inner sep=6pt, align=center, dashed},
    svc/.style={draw=black, rounded corners=2pt, thick, fill=white, inner sep=6pt, align=center},
    iface/.style={circle, draw=black, fill=white, minimum size=6pt, inner sep=0pt},
    dflow/.style={-Latex, very thick, draw=edgeData},
    cflow/.style={-Latex, thick, draw=edgeCtrl, dashed},
    eflow/.style={-Latex, thick, draw=edgeEvt, dotted},
    title/.style={font=\bfseries\small, anchor=west},
    note/.style={draw=black!30, fill=black!3, rounded corners=2pt, inner sep=4pt, font=\footnotesize},
    file/.style={draw=usdBlue, rounded corners=2pt, thick, fill=usdBlue!6, inner sep=4pt},
    layer/.style={draw=usdGreen, rounded corners=2pt, thick, fill=usdGreen!6, inner sep=4pt},
    prim/.style={draw=usdGray, rounded corners=2pt, thick, fill=white, inner sep=3pt},
    legendbox/.style={draw=black!40, rounded corners=2pt, fill=black!3, inner sep=3pt},
    refEdge/.style={-Latex, very thick, draw=usdBlue},
    payloadEdge/.style={-Latex, very thick, draw=usdGreen, dashed},
    variantEdge/.style={-Latex, thick, draw=usdOrange, densely dotted},
}

\begin{document}

\title{Tokenized Avatar Composition in a USD--ECS Runtime for Mixed Reality}

\author{Llogari~Casas, Marc~Lidon, and~Kenny~Mitchell%
\thanks{L.~Casas and M.~Lidon are with Kaleidoscop Reality, Terrassa, Barcelona, Spain (e-mail: llogari@kaleidoscop.net).}%
\thanks{K.~Mitchell is with Creative Cridhe, Biggar, Scotland, United Kingdom.}}

\markboth{IEEE Computer}%
{Casas \MakeLowercase{\textit{et al.}}: Tokenized Avatar Composition in a USD--ECS Runtime for Mixed Reality}

\maketitle

\begin{abstract}
Real-time avatars are central to games, social computing, and Mixed Reality (MR), but existing pipelines often resolve modular asset descriptions into monolithic runtime objects, making live customization and generative updates difficult. This article presents a runtime architecture that maps Universal Scene Description layers, composition arcs, and variant selections into Entity–Component System state, allowing affected components to be updated without rebuilding the complete avatar. The same declarative structure is serialized into a grammar-constrained token representation so that generative samplers can produce schema-valid avatar specifications from catalog-registered assets. A reference implementation on an iPhone 17 Pro Max holds the 60 frames/s budget at the median frame time with live face tracking, switches tested hair or attire variants in a median of 23\,ms once assets are resident—about $3.9\times$ faster than a full rebuild—and roughly 0.6\,s end-to-end including cloud texture transfer. Externally generated textures are incorporated asynchronously as USD material overrides without interrupting animation. The evaluation demonstrates the feasibility of the architecture on one mobile platform; learned sequence generation, cross-platform portability, perceptual quality, and broader scalability remain subjects for future work.
\end{abstract}

\begin{IEEEkeywords}
Avatars, mixed reality, Universal Scene Description, Entity--Component System, tokenization, generative content, real-time systems
\end{IEEEkeywords}

\begin{figure*}[!t]
\centering
	\includegraphics[width=\linewidth]{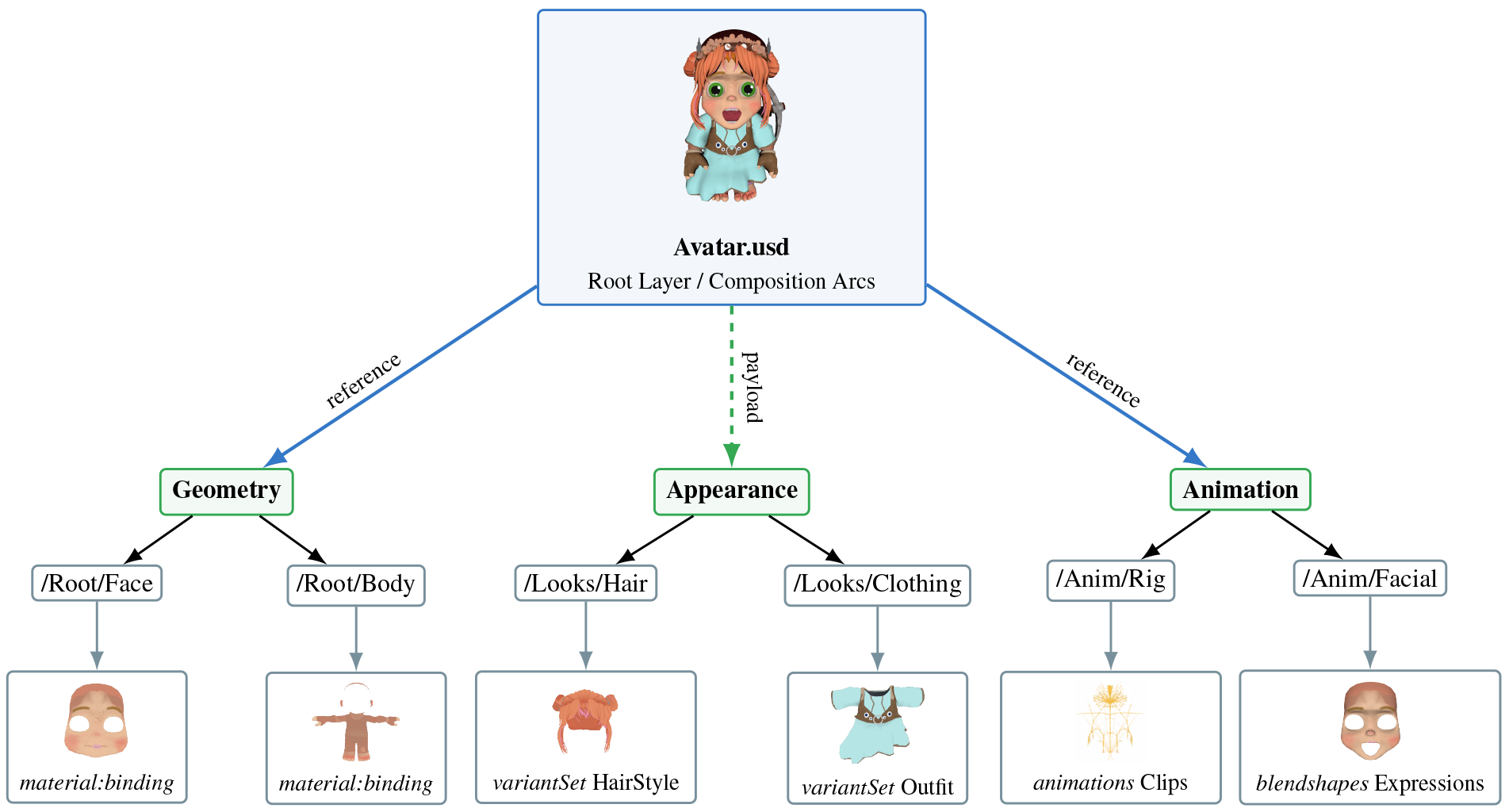}
	\caption{USD-based modular avatar representation that composes geometry, appearance and animation through composition arcs (references, payloads) and variant sets, enabling the procedural generation of Mixed Reality avatars from different USD layer selections and component assemblies. This layered structure also defines the discrete decision space that our tokenization serializes for generative avatar composition.}
	\label{fig:usd_teaser_top}
\end{figure*}

\IEEEPARstart{A}{vatars} are a central element of games, social virtual environments, and Mixed Reality (MR) experiences, where they must balance expressiveness, customization, and performance under strict real-time constraints. In practice, avatar pipelines remain fragmented: asset authoring is decoupled from runtime execution, and modifying appearance or behavior frequently requires rebuilding engine-specific assets. Declarative representations offer modularity, semantic structure, and interoperability, while procedural runtimes offer efficient execution and adaptation—yet existing pipelines resolve declarative descriptions offline into monolithic assets that runtimes consume with little awareness of the original semantics, restricting incremental adaptation and complicating expressive or generative content.

This paper presents a declarative–procedural framework that bridges asset description and real-time execution by \emph{operationalizing declarative avatar specifications as incrementally executable runtime state}: declarative descriptions map into an Entity–Component System (ECS) runtime with fine-grained updates, so appearance, expressive behavior, and generative assets change without rebuilding the avatar or disrupting ongoing animation. Three requirements drive the design: \emph{interoperability} across authoring tools and runtimes, \emph{real-time performance} on consumer mobile hardware, and \emph{incremental adaptivity} through component-level updates. Expressive subsystems—viseme-driven speech articulation, emotion-based animation scheduling, and blendshape-driven facial animation—run as standalone ECS systems stable across appearance changes, and AI-generated textures integrate as runtime-safe material overrides. Finally, the avatar specification itself becomes generative: its composition structure is serialized into a discrete token vocabulary whose grammar guarantees schema-valid specifications, which are then submitted to catalog, resolution, and runtime checks before assembly.

This work investigates three questions. \textbf{RQ1:} Can a layered USD avatar specification be mapped into incrementally updatable ECS state without rebuilding unaffected geometry, animation, and material components? \textbf{RQ2:} Can the discrete composition decisions in a modular avatar specification be represented by a grammar that produces schema-valid and catalog-compatible specifications? \textbf{RQ3:} What runtime costs are associated with avatar assembly, incremental variant changes, expressive systems, and generated-material integration on the evaluated mobile platform? Accordingly, this article makes four contributions:

\begin{itemize}
	\item \textbf{Incremental USD--ECS execution.} A mapping from resolved USD prims, variants, and metadata into ECS components, including insertion, replacement, and removal operations.

	\item \textbf{Grammar-constrained avatar composition.} A token vocabulary and schema-derived grammar for representing combinations of catalog-registered geometry, appearance, and animation.

	\item \textbf{Runtime-safe integration of generated materials.} An asynchronous path through which externally generated textures are registered as USD material overrides and bound without rebuilding geometry or animation state.

	\item \textbf{Prototype evaluation.} Measurements of frame rate, memory use, assembly latency, variant-switching latency, grammar-validity rates, and generated-material integration on an iPhone 17 Pro Max.
\end{itemize}

\section{Related Work}
\label{sec:relatedwork}

\subsection{Avatar Systems in Games and MR}
\label{sec:avatar-systems}

Commercial platforms illustrate the trade-offs of current avatar systems. Epic's MetaHumans \cite{Fang2021} deliver photorealistic characters with detailed rigs and blendshape libraries for film and AAA production \cite{alcantara2024}, but remain tied to Unreal Engine and high-end compute, restricting lightweight or mobile MR deployment. Roblox prioritizes scale and user-driven customization through modular, part-based avatars \cite{Kang2022}, yet is bound to a proprietary ecosystem with limited interoperability. Unity's Data-Oriented Technology Stack (DOTS) demonstrates ECS scalability in practice, but only within Unity's ecosystem.

On the academic side, Bailenson et al. \cite{Bailenson2004} introduced \emph{transformed social interaction}, showing how avatar appearance and behavior influence communication and trust, while Slater et al. \cite{Slater2010} demonstrated that users readily identify with avatars when visuomotor contingencies are preserved—so avatar systems must balance technical scalability with the psychological dimensions of embodiment. Existing systems demonstrate modular authoring, scalable runtime execution, or generative asset creation, but the cited literature does not provide the same combination of schema-derived tokenization, incremental USD-to-ECS mapping, runtime material overrides, and bidirectional persistence evaluated in this prototype.

\subsection{Procedural Content Generation Pipelines}
\label{sec:procedural-generation}

Procedural Content Generation (PCG) has long enabled scalable asset creation, from early rule-based grammars producing terrains, plants and cities \cite{Parish2001} to modern deep learning approaches that extend PCG to textures, levels, and 3D content \cite{Liu2020}. In the avatar domain, FaceMaker offers parameterized facial sliders for stylized avatars \cite{Schwind2017}, and learned motion synthesis generates diverse, reusable animations \cite{Holden2023}; both, however, are confined to predefined design spaces or offline authoring.

Generative AI expands these pipelines further. TexDreamer synthesizes semantic UV textures for 3D humans \cite{Liu2024}, StyleAvatar3D adapts text-conditioned diffusion to avatar appearance \cite{Zhang2023}, and ControlNet \cite{Lvmin2023} enables spatially aligned synthesis such as generating attire directly from UV maps. Beyond image space, autoregressive models over tokenized 3D representations—MeshGPT for triangle meshes \cite{Siddiqui2024} and SceneScript for structured scene descriptions \cite{Avetisyan2024}—show that discrete sequence modeling extends naturally to 3D content, but they generate raw geometry or layout without addressing the composition structure of rigged, animatable characters. Across these efforts, generative methods remain one-off offline processes; our framework instead embeds them as first-class ECS components driven by declarative USD descriptions, resolved and adapted in real time.

\subsection{USD in Graphics and XR Ecosystems}
\label{sec:usd-graphics}

Universal Scene Description (USD), introduced by Pixar for large-scale film production assets \cite{pixarusd2020}, combines a layered scene graph, composition arcs (references, payloads, variants), and a strong separation between declarative description and concrete instantiation, suiting it for modular authoring and interchange across digital content creation (DCC) tools \cite{Pedlingham2025}. Within XR, its non-destructive composition supports multi-user collaboration \cite{Tran2023}, with industry adoption spanning NVIDIA Omniverse, Apple's Reality Composer Pro, and Autodesk tools.

Despite this, USD is typically a static exchange format: stages are resolved offline and baked into engine-specific representations, while runtime systems such as ECS manage live state through proprietary schemas. Integrating the two extends USD's role from offline asset to first-class runtime component in live MR systems. Table~\ref{tab:comparison} positions the proposed prototype against these system categories, distinguishing implemented and evaluated capabilities from designed-but-unvalidated ones.

\begin{table*}
	\centering
	\caption{Capability comparison with related system categories. ``Designed'' denotes capabilities implemented in the prototype but not yet validated beyond the evaluated platform and catalog.}
	\label{tab:comparison}
	\footnotesize
	\begin{tabular*}{\textwidth}{@{\extracolsep{\fill}}>{\raggedright\arraybackslash}p{2.3cm} >{\raggedright\arraybackslash}p{1.8cm} >{\raggedright\arraybackslash}p{2.0cm} >{\raggedright\arraybackslash}p{3.0cm} >{\raggedright\arraybackslash}p{2.6cm} >{\raggedright\arraybackslash}p{2.0cm}@{}}
		\toprule
		\textbf{System category} & \textbf{Declarative composition} & \textbf{Incremental update} & \textbf{Grammar-constrained generation} & \textbf{Generated-material integration} & \textbf{Portability} \\
		\midrule
		Commercial modular avatars & Partial & System dependent & No & Limited & Proprietary \\
		\addlinespace
		Offline generative avatar systems & Limited & No & Model dependent & No & Model dependent \\
		\addlinespace
		USD production pipelines & Yes & Usually offline & No & Limited & Yes \\
		\addlinespace
		Proposed prototype & Yes, (implemented) & Yes, (evaluated) & Yes, via catalog composition (evaluated) & Yes, (evaluated) & Yes, (evaluated on iOS only) \\
		\bottomrule
	\end{tabular*}
\end{table*}

\section{System Design}
\label{sec:systemdesign}

\begin{figure*}[t]
	\centering
	\includegraphics[width=\linewidth]{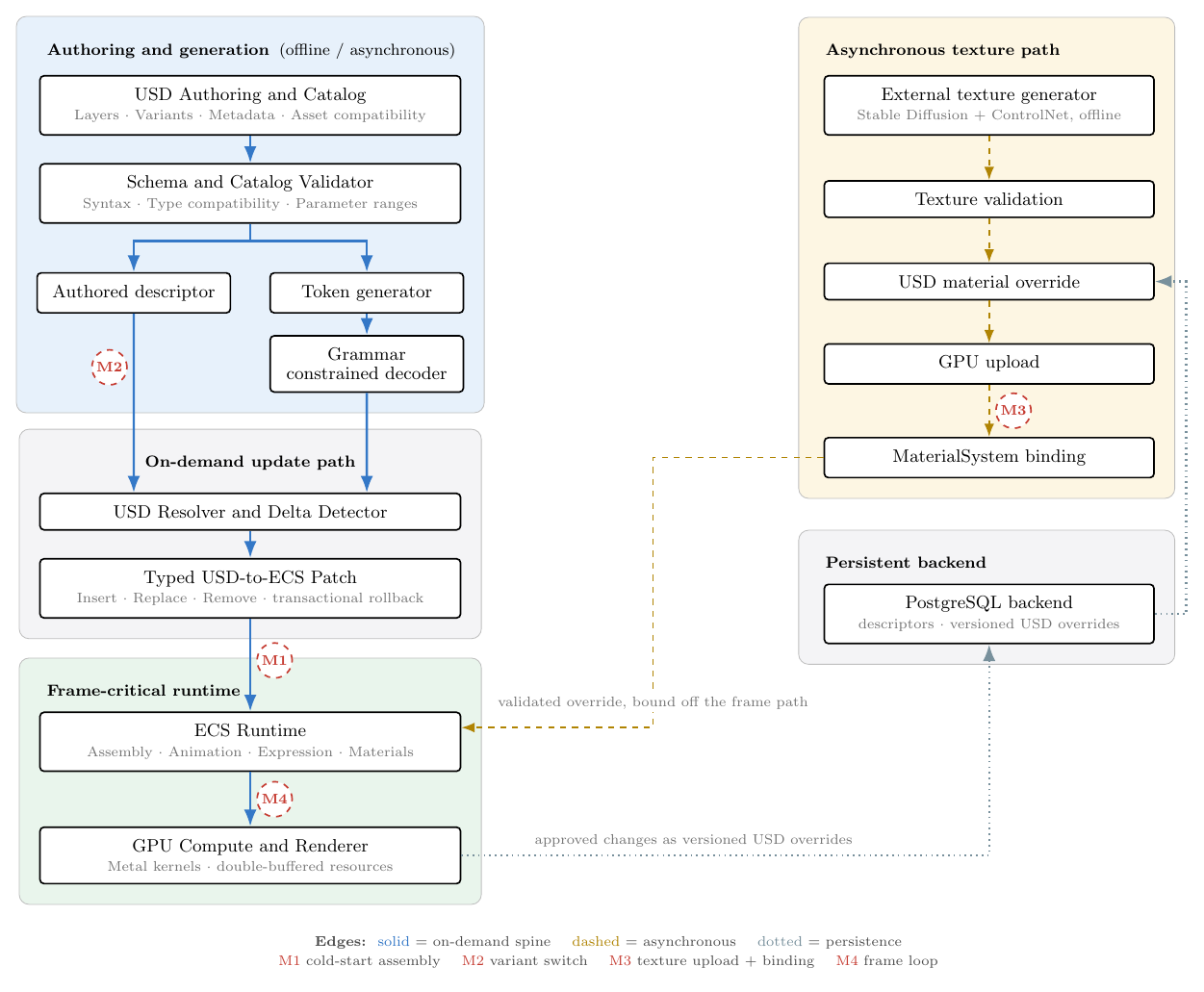}
	\caption{Architecture and execution boundaries. Authored or generated avatar specifications first pass schema and catalog validation before resolution into a typed USD delta. The mapper converts the delta into ECS insertion, replacement, and removal operations. Texture generation occurs outside the frame-critical loop; validated material overrides are uploaded and bound asynchronously, and approved runtime changes persist as versioned USD overrides in the backend. Dashed red markers (M1--M4) identify the operations measured in the evaluation; the token generator shown is the implemented grammar-constrained sampler.}
	\label{fig:pipeline_architecture}
\end{figure*}

Our system couples \emph{Universal Scene Description (USD)}, a declarative, portable specification of avatar assets, with a \emph{runtime Entity–Component System (ECS)} that executes procedural assembly, adaptation, and animation. USD encodes \textit{what} an avatar is (geometry, materials, animation data, and configuration via composition arcs and variant sets), while ECS governs \textit{how} it behaves at run time (entities as identifiers, components as data, systems as update logic). Authors define modular avatars once as USD layer stacks and variant selections, then instantiate, customize, and animate them deterministically across devices without re-authoring (Fig.~\ref{fig:usd_teaser_top}). While both USD and ECS are established technologies, their na\"ive combination does not yield a live runtime system; our contribution is the incremental execution model, deterministic mapping, and bidirectional persistence that keep declarative descriptions authoritative throughout execution.

\subsection{USD as Declarative Representation}
\label{sec:usd_representation}

A key property leveraged in our framework is USD's separation between \emph{composition} and \emph{evaluation}: layered asset descriptions are authored independently and resolved only at runtime, so avatar definitions remain invariant while their realization adapts to different execution contexts.

Each avatar is anchored by a root descriptor (\texttt{Avatar.usd}) composing geometry, appearance, and animation layers through references, payloads, and variant sets (Fig.~\ref{fig:usd_teaser_top}). Stylistic choices are expressed through variant selection, and all modifications are \emph{non-destructive layer edits}: alternative appearances or AI-generated textures become overriding material layers rather than destructive rewrites, so the same descriptor and layer stack are intended to yield equivalent composition when asset versions, resolver context, and platform capabilities are consistent. USD metadata additionally attaches semantic annotations, such as expressive parameters or user preferences, directly to descriptors.

\subsection{ECS as Runtime Execution Model}
\label{sec:ecs_execution}

The ECS governs procedural execution, decoupling data from behavior and enabling parallel scheduling on mobile MR devices. Each avatar decomposes into \emph{entities} (integer handles) with lightweight \emph{components} stored in a structure-of-arrays (SoA) layout, corresponding directly to resolved USD prims: mesh (vertex buffers and indices), material (shader parameters and texture references), animation (skeletal transforms or blendshape weights), and preference (user-driven parameters such as selected variants). Aligning component schemas with USD semantics maps each declarative asset into runtime state without duplication or vendor-specific logic.

Behavior lives in \emph{systems} that iterate over entities matching their component signatures—the \texttt{SkinningSystem} applies GPU-driven linear blend skinning, the \texttt{ExpressionSystem} updates blendshape weights from facial input streams, the \texttt{MaterialSystem} manages texture bindings—running in parallel when signatures are disjoint. Updates are \emph{incremental}: switching clothing styles resolves to a different USD variant and rebinds only the \texttt{Material} component, leaving skeletal and mesh data intact.

As formally described in equation \ref{equ:system}, each system $S_\Sigma$ with component signature $\Sigma$ executes a deterministic per-frame update

\begin{equation}
	x^{\Sigma}_{t+1} = S_{\Sigma}\bigl(x^{\Sigma}_{t},\, u_{t}\bigr),
	\label{equ:system}
\end{equation}

where $x^{\Sigma}_{t}$ is the state of the components matching $\Sigma$ at frame $t$ and $u_{t}$ represents frame-level inputs or events. Each frame, the scheduler executes systems $\{S_{\Sigma_1},\dots,S_{\Sigma_n}\}$ with conflicts resolved by dependency ordering, so avatar state evolves deterministically from its declarative specification.

Runtime state is also written back to USD for persistence as new layers, available to downstream tools and future sessions; since the ECS does not distinguish authored from generated assets once represented in USD, the same systems apply seamlessly. To formalize the coupling, let $\mathcal{U}$ denote the resolved USD stage and $E$ the set of ECS entities. A mapping $\phi: \mathcal{U} \rightarrow \bigcup_{e \in E} C_e$ translates prims into components, and each composition change $\Delta \mathcal{U}$ induces an incremental update applied only to affected components, as detailed in equation \ref{equ:components}:

\begin{equation}
	A_{t+1} = A_t \oplus \phi(\Delta \mathcal{U}_t),
	\label{equ:components}
\end{equation}

where $A_t$ is the set of components at time $t$ and $\oplus$ applies a \emph{typed patch} containing component insertions, replacements, and removals. In the implementation, the mapper derives this patch uniformly across change types: variant removal and payload unloading remove the affected components, deleted references remove the components they introduced, replaced materials and geometry or rig changes remove the stale component before inserting its successor, and invalid or missing assets cause the patch to be rejected. Patches apply transactionally, so a failed or partially resolvable update rolls back and leaves $A_t$ unchanged. This formalism captures the principle that USD specifies the invariant structure, while ECS incrementally realizes its runtime manifestation.

\subsection{Tokenized Avatar Composition Space}
\label{sec:tokenization}

\begin{figure*}[!t]
	\centering
	\includegraphics[width=\linewidth]{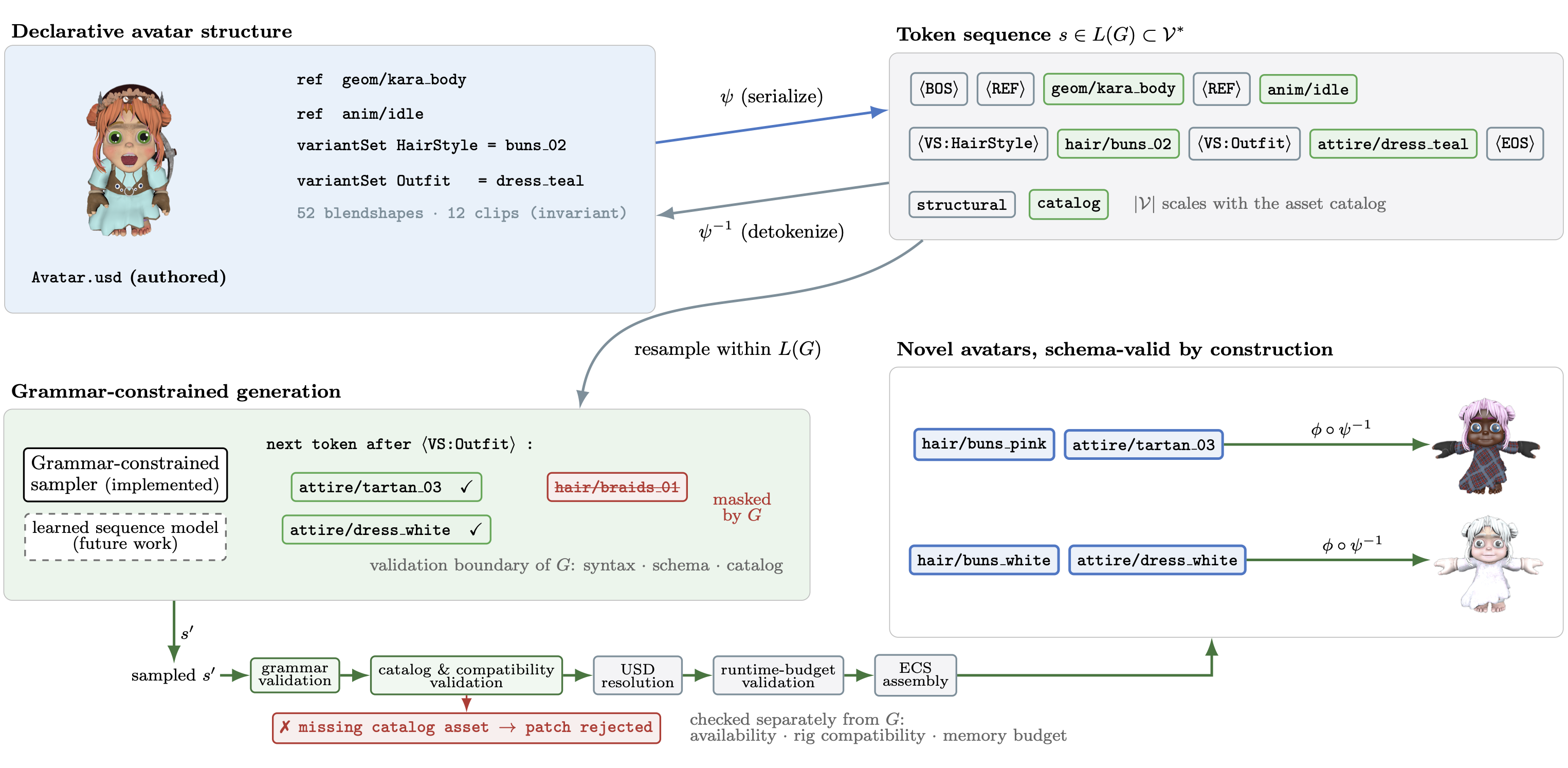}
	\caption{Tokenization of the USD avatar structure. The resolved declarative composition of an authored avatar (left) is serialized by $\psi$ into a token sequence (right) over structural and catalog tokens. A sequence generator constrained by the grammar $G$ (bottom left) resamples catalog tokens---continuations disallowed by $G$ are masked---producing novel sequences $s'$ that detokenize ($\psi^{-1}$) and map through $\phi$ into ECS components, yielding novel avatars that are schema-valid by construction (bottom right). The generator shown is the implemented grammar-constrained sampler. Grammar-constrained decoding guarantees syntactic and schema validity under the current grammar; catalog resolution, rig compatibility, asset availability, and performance constraints are checked in the separate validation stages shown at the bottom, where a failing check rejects the patch before assembly.}
	\label{fig:tokenization}
\end{figure*}

A direct consequence of the declarative design is that a complete avatar is determined by a finite sequence of discrete decisions—which layers are referenced and which option each variant set selects—so we define an explicit \emph{tokenization} of the composition space, casting avatar generation as sequence generation (Fig.~\ref{fig:tokenization}).

Formally, we construct a token vocabulary $\mathcal{V}$ from the avatar schema. \emph{Structural tokens} delimit composition scopes, opening and closing references, payloads, and variant sets; \emph{catalog tokens} name concrete assets registered in the backend descriptor tables (e.g., \texttt{hair/curly\_02}, \texttt{attire/tartan}); where a schema declares bounded continuous attributes, \emph{parameter tokens} encode them through uniform quantization; the evaluated schema declares none. A serializer $\psi$ maps every resolvable avatar descriptor to a token sequence $s = (t_1, \dots, t_n)$ by deterministic pre-order traversal of the composition hierarchy. Because any continuous parameters are quantized, exact invertibility holds over the quantized descriptor domain $\mathbb{U}_q$, and every grammatical sequence detokenizes into a schema-valid descriptor, as expressed in equation \ref{equ:token}:

\begin{equation}
\begin{split}
	\psi^{-1}(\psi(\mathcal{U}_q)) &= \mathcal{U}_q \quad \forall\, \mathcal{U}_q \in \mathbb{U}_q,\\
	\psi^{-1}(s) &\in \mathbb{U}_{\mathrm{schema}} \quad \forall\, s \in L(G),
\end{split}
\label{equ:token}
\end{equation}

where $L(G)$ is the language induced by a grammar $G$ derived mechanically from the USD schema: each variant set admits exactly one token from its declared domain, references must name catalog assets of a compatible type, and parameter tokens must fall within declared ranges. Two properties make this representation practical. First, $\mathcal{V}$ scales with the asset catalog rather than with the number of avatars, so extending the vocabulary is simply a matter of registering new assets in the backend. Second, validity is layered, and the grammar guarantees only its lower layers: a specification may be \emph{syntactically valid} (conforms to $G$), \emph{schema valid} (permitted fields and parameter ranges), \emph{catalog compatible} (references available assets of compatible types), \emph{runtime resolvable} (all referenced payloads can be loaded), and \emph{performance compliant} (satisfies a specified device budget). $G$ guarantees the first two by construction and catalog compatibility under a fixed catalog; runtime availability and performance must be checked separately.

For the evaluated catalog, the vocabulary comprises seven structural token types (two sequence delimiters, a reference marker, and four variant-set markers) and 72 catalog tokens covering the texture alternatives of six characters across the eyes, body, clothes, and hair categories (three options per category per character), alongside fixed references to each character's rig and its twelve animation clips. Serialized sequences therefore have fixed length—two delimiters, the reference pairs, and one token pair per variant set—and the discrete composition space spans $6 \times 3^{4} = 486$ texture compositions before generated-texture overrides. Catalog assets carry monotonically increasing versions—part versions in the deployed backend have reached v17 over the prototype's development—and are retired by soft deletion, so previously serialized sequences remain resolvable against their recorded versions.

This construction makes the avatar specification itself generative. Any process that emits token sequences—uniform or preference-weighted samplers among them—becomes an avatar generator, and grammar-constrained decoding (masking tokens disallowed by $G$ at each step) ensures every sample is well-formed and schema-consistent without post-hoc repair. Because a generated sequence detokenizes into ordinary layer and variant selections, it enters the runtime through the same mapping $\phi$ of equation \ref{equ:components}: a novel avatar is assembled along the standard cold-start path, while an edit to an existing avatar reduces to an incremental variant switch. Generation in composition space is complementary to texture-space synthesis (``\nameref{sec:ai_textures}''), which varies continuous appearance within a fixed structure.

\subsection{Overall Architecture}
\label{sec:overall_architecture}

Figure \ref{fig:pipeline_architecture} illustrates the staged control and data flow: authoring and compositing in USD, resolving and mapping to ECS components, system-level execution, and persistence. At runtime, each USD prim type maps to a component schema, and systems operate in a structured pipeline—assembly systems bind geometry and material buffers, animation systems update skeletal and blendshape states, and material systems integrate AI-generated texture layers as dynamic overrides. The rendering stage sustains $>$60\,FPS on mobile hardware with Metal compute shaders, while runtime modifications are serialized back into USD layers for bidirectional consistency. Avatars authored once can instantiate across MR platforms without reauthoring, although the present prototype is validated only on iOS.

\section{Implementation}
\label{sec:implementation}

The runtime comprises a Swift-based ECS engine executing entirely on-device, a Metal GPU pipeline, and a PostgreSQL backend orchestrating persistent descriptors and assets—communicating asynchronously so orchestration never touches frame-critical execution.

\subsection{Runtime ECS Engine}
\label{sec:runtime_swift}

Each avatar is an \texttt{Entity} associated with \texttt{Components} (\texttt{Mesh}, \texttt{Material}, \texttt{Animation}, \texttt{Expression}) stored in a structure-of-arrays layout for cache locality and SIMD parallelism. A lightweight scheduler invokes \texttt{Systems} in dependency order; systems are registered dynamically, so optional modules (viseme articulation, emotion scheduling) can be added or removed without altering the core loop.

Dirty-flag tracking ensures only modified components reach systems each frame, and a \texttt{USDMapper} maps resolved stages into entities bidirectionally, writing changes back as USD overrides. PostgreSQL queries run in asynchronous tasks committed through thread-safe queues, so network latency never stalls the rendering loop.

\subsection{Interactive GPU Pipeline}
\label{sec:gpu_metal}

Performance-critical systems pair with Metal compute kernels operating directly over the SoA buffers for coalesced memory access. A skinning kernel applies linear blend skinning in parallel, writing directly into GPU buffers consumed by the render pass and sustaining real-time animation for avatars with tens of thousands of vertices; a material kernel patches shader parameters and texture descriptors, so AI-generated textures change only descriptor tables for seamless hot-swapping. Kernels dispatch asynchronously with double-buffered resources, overlapping animation, expression, and material updates with rendering to sustain $>$60\,FPS with all expressive systems enabled.

\subsection{Persistent Database Orchestration}
\label{sec:backend_pg}

A PostgreSQL service is the authoritative source of truth for avatar descriptors, user preferences, and versioned assets. On startup, each client requests the descriptor set for its avatar type as compact JSON payloads, mapped into USD composition arcs before translation into ECS components. Updates flow both ways: user-driven changes serialize back as USD overrides with timestamped versioning so other clients resolve the same avatar consistently, and a newly synthesized texture's descriptor written to the \texttt{avatar\_textures} table is registered by a trigger as a new USD material variant, available to all clients without code changes. Database communication is non-blocking, with descriptor queries resolving in under 20\,ms over standard Wi-Fi, well below the frame budget.

\subsection{Standalone ECS Systems as Components}
\label{sec:prior_components}

To demonstrate extensibility, we incorporate pipelines that could function as standalone subsystems but are here encapsulated as ECS components operating over USD descriptors; enabling or disabling a module is a matter of toggling components.

\begin{table*}
	\centering
	\caption{Runtime performance on iPhone 17 Pro Max (A19 Pro, iOS 26.5), rendering pinned to 60\,FPS on the 120\,Hz display, against the managed cloud backend. \emph{Top left:} grammar-sampled avatars sharing the same underlying geometry. \emph{Top right:} the texture-space generation route measured in the one-time operations rows---\emph{(a)} an artist-authored baseline outfit and \emph{(b--e)} AI-generated outfits created from UV maps in under one minute each using ControlNet and Stable Diffusion, with the corresponding generated UV maps below each render. Panels \emph{(b--e)} are AI-generated visual interpretations loosely inspired by Filipino formal wear, an American flag theme, Scottish tartan, and Spanish Sevillana dress, rather than authentic representations of those cultures. \emph{Middle:} frame-loop statistics---in the steady-state scalability captures, every frame met the 16.67\,ms vsync deadline at every population size ($\approx$900 frames per count, SD $<$ 0.002\,ms), and memory grows by $\approx$2.4\,MB per additional avatar through geometry and material sharing. \emph{Bottom:} one-time and asynchronous operations, where ``warm'' rows measure with all assets resident in memory, ``end-to-end'' rows include per-texture network transfer, and the warm variant-switch p95 reflects first-trial shader warm-up.}
	\label{tab:performance}
	\begin{minipage}[t]{0.417\linewidth}\includegraphics[width=\linewidth]{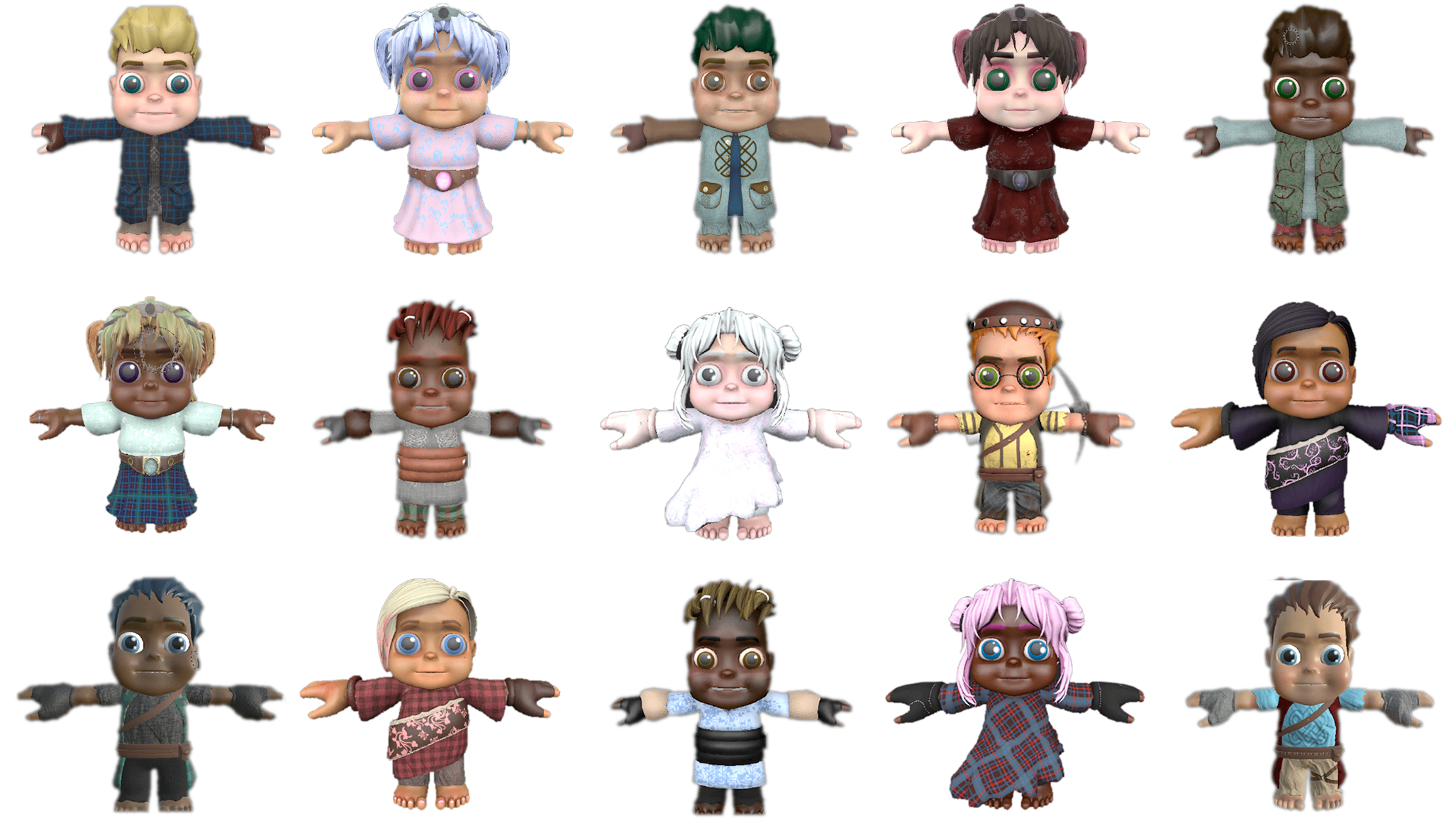}\end{minipage}\hfill
	\begin{minipage}[t]{0.572\linewidth}\includegraphics[width=\linewidth]{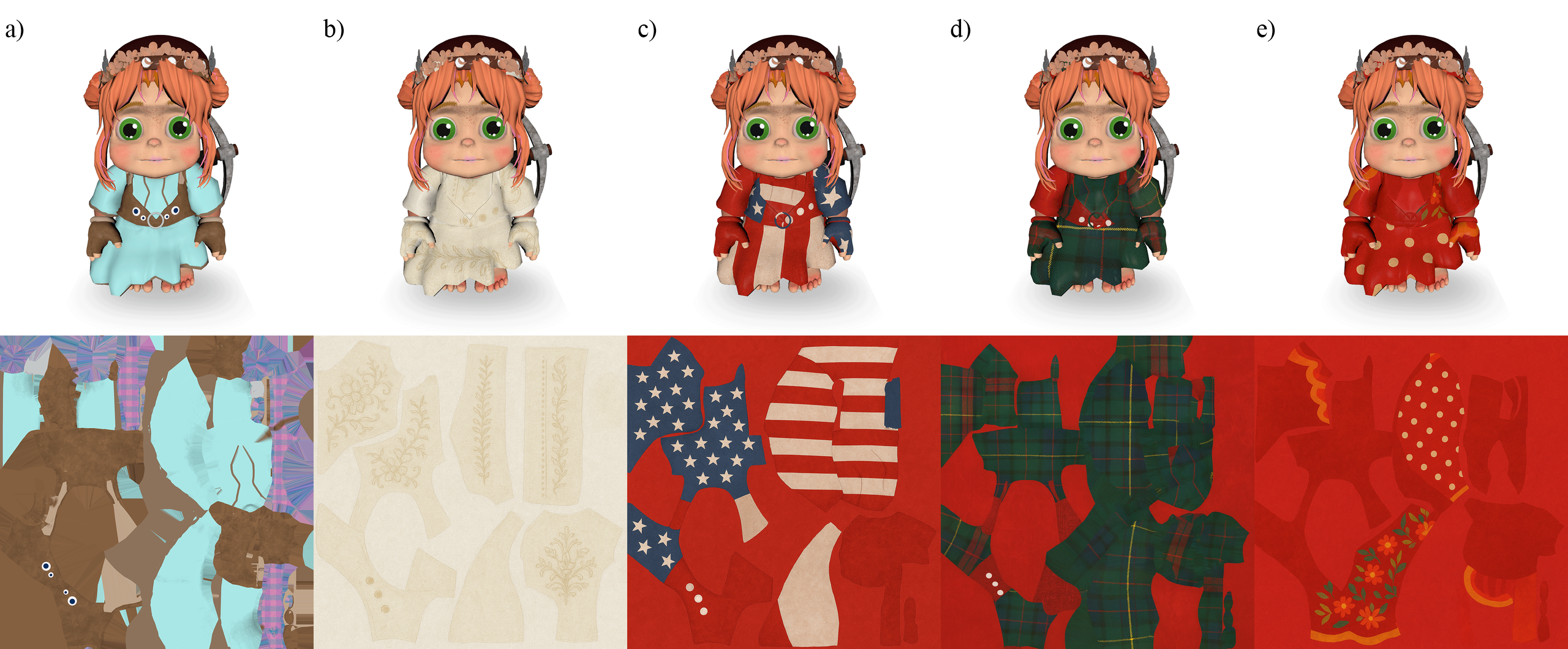}\end{minipage}\\[8pt]
	\begin{tabular*}{\textwidth}{@{\extracolsep{\fill}}l c c c c@{}}
		\toprule
		\textbf{Frame time, one face-tracked avatar (60\,s interactive)} & \textbf{Median} & \textbf{Mean} & \textbf{p95} & \textbf{Frames} \\
		\midrule
		milliseconds & 16.7 & 22.0 & 33.3 & 2{,}731 \\
		\bottomrule
	\end{tabular*}\\[10pt]
	\begin{tabular*}{\textwidth}{@{\extracolsep{\fill}}l c c c c c@{}}
		\toprule
		\textbf{Steady-state scalability (15\,s per count)} & \textbf{1} & \textbf{5} & \textbf{10} & \textbf{25} & \textbf{50} \\
		\midrule
		Median frame time (ms) & 16.7 & 16.7 & 16.7 & 16.7 & 16.7 \\
		Memory (MB) & 583 & 592 & 604 & 641 & 702 \\
		\bottomrule
	\end{tabular*}\\[10pt]
	\begin{tabular*}{\textwidth}{@{\extracolsep{\fill}}l c c c c c@{}}
		\toprule
		\textbf{One-time and asynchronous operations} & \textbf{Mean (ms)} & \textbf{SD (ms)} & \textbf{Median (ms)} & \textbf{p95 (ms)} & \textbf{n} \\
		\midrule
		Avatar assembly, warm (scene rebuild + rebind) & 89.2 & 44.4 & 90.9 & 180.2 & 20 \\
		Variant switch, warm (material rebind only) & 42.4 & 48.4 & 23.3 & 139.9 & 20 \\
		Variant switch, end-to-end (incl.\ texture fetch) & 589.5 & 51.7 & 601.7 & 662.2 & 20 \\
		Full rebuild, end-to-end (incl.\ texture fetch) & 589.6 & 46.6 & 577.2 & 685.6 & 20 \\
		Generated-texture download (2K, cloud) & 106.8 & 74.7 & 90.3 & 128.8 & 20 \\
		Generated-texture decode & 0.16 & 0.05 & 0.15 & 0.24 & 20 \\
		Material bind to visible frame & 41.5 & 6.7 & 40.2 & 46.5 & 20 \\
		Backend descriptor query (cloud) & 188.1 & 26.7 & 182.7 & 218.7 & 50 \\
		\bottomrule
	\end{tabular*}
\end{table*}

\subsubsection{AI-Generated UV Textures}
\label{sec:ai_textures}

To extend appearance beyond handcrafted asset libraries, we employ Stable Diffusion \cite{Rombach2022} with ControlNet conditioning \cite{Lvmin2023} to synthesize attire textures from UV map inputs. ControlNet constrains the diffusion process to align generated patterns with garment seams and body regions, leaving geometry and animation untouched; the prompt-driven, UV-aligned maps re-enter the USD stage as non-destructive material override layers that the \emph{MaterialSystem} binds automatically. Table~\ref{tab:performance} (bottom) shows an artist-authored baseline (a) and AI-generated attire from distinct cultural design references (b–e), each synthesized in under one minute on a desktop GPU.

\subsubsection{Viseme-Driven Speech Articulation}

Building on prior avatar articulation work \cite{Casas2023}, a speech subsystem streams viseme timing directly from the on-device text-to-speech engine. Each callback provides a viseme identifier and timestamp, which the \emph{VisemeSystem} converts into weighted coefficients scheduled against the audio playback clock for tight audiovisual synchronization without offline preprocessing.

\subsubsection{Emotion/State Scheduling}

Building on prior work in emotionally intelligent avatars \cite{Casas2024}, sentiment is inferred on-device with Apple's \emph{NLTagger} sentence-level classifier; each utterance's label drives the \emph{EmotionSystem}, whose state machine selects animation presets and emits eased curves that the \emph{AnimationSystem} blends with concurrent viseme and expression signals. Per-sentence classification keeps latency below 10\,ms on modern mobile devices.

\subsubsection{Blendshape Integration}

Facial animation is parameterized by ARKit's standardized set of 52 blendshape coefficients, each $b_j \in [0,1]$ encoding the normalized activation of a facial muscle group (e.g., \texttt{mouthSmileLeft}, \texttt{browInnerUp}), streamed at frame rate and captured into SoA component data:
\[
B_t = \{\, b_1^t, b_2^t, \ldots, b_{52}^t \,\},
\]
where $B_t$ is the blendshape state vector at time $t$. The \emph{ExpressionSystem} applies $B_t$ to the rig by driving morph targets in a GPU-assisted skinning pass. Because coefficients live in ECS components, other systems can blend or override channels via weighted composition:
\[
\tilde{b}_j^t = \alpha_j b_j^t + \beta_j v_j^t + \gamma_j e_j^t,
\]
where $v_j^t$ and $e_j^t$ are viseme and emotion contributions and $(\alpha_j,\beta_j,\gamma_j)$ are scheduler-defined weights. Since geometry and rig topology remain constant, variant switching only rebinds materials while blendshape mappings persist.

\section{Evaluation}
\label{sec:Evaluation}

We evaluate on an iPhone 17 Pro Max (A19 Pro, 12\,GB RAM) running iOS 26.5, charging over its wired port throughout, with the catalog served by a managed cloud PostgreSQL backend (Supabase). The 120\,Hz ProMotion display is pinned to 60\,FPS during capture ($\approx$16.67\,ms frame budget); frame times are collected from the SceneKit render callback over a 60-second capture with live ARKit face tracking active, and one-time operations report per-operation statistics with the stated trial counts (Table~\ref{tab:performance}). With a face-tracked avatar and all expressive channels active, the median frame time sits exactly at the 60\,FPS budget (16.7\,ms; mean 22.0\,ms, 95th percentile 33.3\,ms over 2{,}731 frames), with a resident memory footprint of 581\,MB including the AR session.

The lower block of Table~\ref{tab:performance} separates the architectural cost of an operation from its end-to-end user latency. With assets resident, a variant switch re-binds only material components and is roughly $3.9\times$ faster than rebuilding the complete scene, directly quantifying the benefit of incremental execution (RQ1). End-to-end, both operations converge to $\approx$0.6\,s because per-texture cloud transfer dominates—motivating the asynchronous path, where downloads and decodes occur off the frame loop and only the final bind (about two frames) touches the render path.

To test grammar-constrained generation (RQ2), we sampled 1{,}000 specifications per condition over the live catalog. All 1{,}000 grammar-constrained samples were schema-valid and catalog-compatible, versus 0 of 1{,}000 for unconstrained sampling over the same vocabulary. The 1{,}000 constrained samples covered 429 of the 486 discrete compositions, matching the 424 expected under uniform sampling. Serialization costs are negligible: tokenization averaged 3.4\,$\mu$s and detokenization with catalog resolution 2.1\,$\mu$s per specification (batches of 10{,}000). Backend descriptor queries resolve in a median of 182.7\,ms against the cloud-hosted catalog and are issued off the frame path.

Scalability (RQ3) was measured in steady state at 1, 5, 10, 25, and 50 simultaneous avatars instantiated as shared-geometry clones (Table~\ref{tab:performance}). The render loop met every 16.67\,ms vsync deadline at every population size with no missed frames, while memory grew by only $\approx$2.4\,MB per additional avatar, reflecting geometry and material sharing among instances. Frame-callback cadence is vsync-quantized, so sub-frame CPU and GPU times are not separable in this probe; the 60-second interactive capture in the first row of Table~\ref{tab:performance}, which includes sheet-presentation transitions, bounds worst-case behavior at two vsync periods (p95 33.3\,ms).

Because USD retains semantic bindings between geometry and material slots, generated textures swap into the avatar at runtime without reauthoring or re-rigging, and persist as USD assets alongside artist-authored materials (Table~\ref{tab:performance}, bottom). The bottleneck is transfer and the offline generative step, not system execution: the on-device cost of making a new texture visible is about two frames.

\section{Discussion and Conclusion}
\label{sec:conclusion}

This work demonstrates a prototype architecture that preserves a modular USD avatar specification while mapping its resolved state into incrementally updatable ECS components. On the evaluated iPhone 17 Pro Max, the implementation held the 60 frames/s budget at the median frame time with live face tracking, reassembled a single avatar in a median of 91\,ms with assets resident, and completed appearance-variant changes in a median of 23\,ms—about $3.9\times$ faster than a full rebuild, with end-to-end changes including cloud texture transfer at roughly 0.6\,s. These measurements establish feasibility for the evaluated asset catalog and device; they do not yet demonstrate portability across engines, devices, or substantially different avatar complexities.

The token representation provides a structured interface for avatar composition, distinguishing our approach from generative methods operating directly in geometry or image space \cite{Zhang2023, Liu2024}. Grammar-constrained decoding can guarantee syntactic and schema validity, while separate catalog and runtime checks remain necessary for asset availability, rig compatibility, memory limits, and execution performance. The current implementation evaluates stochastic and preference-weighted sampling rather than a trained sequence model; consequently, the paper demonstrates a representation suitable for future learned generation, not the effectiveness or quality of a learned avatar generator.

Additional limitations include evaluation on one iOS device, reliance on offline texture synthesis, and the lack of perceptual or user studies. Cross-client synchronization, failure recovery, privacy, generated-asset provenance, and cultural appropriateness also require further investigation. Future work should evaluate learned token generators, compare incremental updates with conventional rebuild pipelines, test multiple hardware classes and graphics APIs, and study whether users perceive generated avatars as coherent, expressive, and appropriate for their intended identities and contexts.

\bibliographystyle{IEEEtran}
\bibliography{template}

\begin{thebibliography}{10}
\providecommand{\url}[1]{#1}
\csname url@samestyle\endcsname
\providecommand{\newblock}{\relax}
\providecommand{\bibinfo}[2]{#2}
\providecommand{\BIBentrySTDinterwordspacing}{\spaceskip=0pt\relax}
\providecommand{\BIBentryALTinterwordstretchfactor}{4}
\providecommand{\BIBentryALTinterwordspacing}{\spaceskip=\fontdimen2\font plus
\BIBentryALTinterwordstretchfactor\fontdimen3\font minus
  \fontdimen4\font\relax}
\providecommand{\BIBforeignlanguage}[2]{{%
\expandafter\ifx\csname l@#1\endcsname\relax
\typeout{** WARNING: IEEEtran.bst: No hyphenation pattern has been}%
\typeout{** loaded for the language `#1'. Using the pattern for}%
\typeout{** the default language instead.}%
\else
\language=\csname l@#1\endcsname
\fi
#2}}
\providecommand{\BIBdecl}{\relax}
\BIBdecl

\bibitem{Fang2021}
\BIBentryALTinterwordspacing
Z.~Fang, L.~Cai, and G.~Wang, ``Metahuman creator the starting point of the
  metaverse,'' in \emph{2021 International Symposium on Computer Technology and
  Information Science (ISCTIS)}, 2021, pp. 154--157. [Online]. Available:
  \url{https://doi.ieeecomputersociety.org/10.1109/ISCTIS51085.2021.00040}
\BIBentrySTDinterwordspacing

\bibitem{alcantara2024}
\BIBentryALTinterwordspacing
J.~C. Alcántara, I.~Tasic, and M.-D. Cano, ``Enhancing digital identity:
  Evaluating avatar creation tools and privacy challenges for the metaverse,''
  \emph{Information}, vol.~15, no.~10, 2024. [Online]. Available:
  \url{https://www.mdpi.com/2078-2489/15/10/624}
\BIBentrySTDinterwordspacing

\bibitem{Kang2022}
\BIBentryALTinterwordspacing
D.~Kang, H.~Choi, and S.~Nam, ``Learning cultural spaces: A collaborative
  creation of a virtual art museum using roblox,'' \emph{International Journal
  of Emerging Technologies in Learning (iJET)}, vol.~17, pp. 232--245, 11 2022.
  [Online]. Available: \url{https://doi.org/10.3991/ijet.v17i22.33023}
\BIBentrySTDinterwordspacing

\bibitem{Bailenson2004}
\BIBentryALTinterwordspacing
J.~N. Bailenson, A.~C. Beall, J.~Loomis, J.~Blascovich, and M.~Turk,
  ``Transformed social interaction: Decoupling representation from behavior and
  form in collaborative virtual environments,'' vol.~13, no.~4, p. 428–441,
  Aug. 2004. [Online]. Available:
  \url{https://doi.org/10.1162/1054746041944803}
\BIBentrySTDinterwordspacing

\bibitem{Slater2010}
\BIBentryALTinterwordspacing
M.~Slater, B.~Spanlang, M.~V. Sanchez-Vives, and O.~Blanke, ``First person
  experience of body transfer in virtual reality,'' \emph{PLoS ONE}, vol.~5,
  no.~5, p. e10564, 2010. [Online]. Available:
  \url{https://doi.org/10.1371/journal.pone.0010564}
\BIBentrySTDinterwordspacing

\bibitem{Parish2001}
\BIBentryALTinterwordspacing
Y.~I.~H. Parish and P.~M\"{u}ller, ``Procedural modeling of cities,'' in
  \emph{Proceedings of the 28th Annual Conference on Computer Graphics and
  Interactive Techniques}, ser. SIGGRAPH '01.\hskip 1em plus 0.5em minus
  0.4em\relax New York, NY, USA: Association for Computing Machinery, 2001, p.
  301–308. [Online]. Available: \url{https://doi.org/10.1145/383259.383292}
\BIBentrySTDinterwordspacing

\bibitem{Liu2020}
\BIBentryALTinterwordspacing
J.~Liu, S.~Snodgrass, A.~Khalifa, S.~Risi, G.~N. Yannakakis, and J.~Togelius,
  ``Deep learning for procedural content generation,'' vol.~33, no.~1, p.
  19–37, Jan. 2021. [Online]. Available:
  \url{https://doi.org/10.1007/s00521-020-05383-8}
\BIBentrySTDinterwordspacing

\bibitem{Schwind2017}
\BIBentryALTinterwordspacing
V.~Schwind, K.~Wolf, and N.~Henze, \emph{FaceMaker—A Procedural Face
  Generator to Foster Character Design Research}, 03 2017, pp. 95--113.
  [Online]. Available: \url{https://doi.org/10.1007/978-3-319-53088-8_6}
\BIBentrySTDinterwordspacing

\bibitem{Holden2023}
\BIBentryALTinterwordspacing
D.~Holden, J.~Saito, and T.~Komura, \emph{A Deep Learning Framework for
  Character Motion Synthesis and Editing}, 1st~ed.\hskip 1em plus 0.5em minus
  0.4em\relax New York, NY, USA: Association for Computing Machinery, 2023.
  [Online]. Available: \url{https://doi.org/10.1145/3596711.3596789}
\BIBentrySTDinterwordspacing

\bibitem{Liu2024}
\BIBentryALTinterwordspacing
Y.~Liu, J.~Zhu, J.~Tang \emph{et~al.}, ``Texdreamer: Towards zero-shot
  high-fidelity 3d human texture generation,'' in \emph{Computer Vision –
  ECCV 2024: 18th European Conference, Milan, Italy, September 29–October 4,
  2024, Proceedings, Part XLVII}.\hskip 1em plus 0.5em minus 0.4em\relax
  Berlin, Heidelberg: Springer-Verlag, 2024, p. 184–202. [Online]. Available:
  \url{https://doi.org/10.1007/978-3-031-72970-6_11}
\BIBentrySTDinterwordspacing

\bibitem{Zhang2023}
\BIBentryALTinterwordspacing
C.~Zhang, Y.~Chen, Y.~Fu \emph{et~al.}, ``Styleavatar3d: Leveraging image-text
  diffusion models for high-fidelity 3d avatar generation,'' \emph{ArXiv}, vol.
  abs/2305.19012, 2023. [Online]. Available:
  \url{https://arxiv.org/abs/2305.19012}
\BIBentrySTDinterwordspacing

\bibitem{Lvmin2023}
\BIBentryALTinterwordspacing
L.~Zhang, A.~Rao, and M.~Agrawala, ``Adding conditional control to
  text-to-image diffusion models,'' 2023. [Online]. Available:
  \url{https://arxiv.org/abs/2302.05543}
\BIBentrySTDinterwordspacing

\bibitem{Siddiqui2024}
\BIBentryALTinterwordspacing
Y.~Siddiqui, A.~Alliegro, A.~Artemov \emph{et~al.}, ``Meshgpt: Generating
  triangle meshes with decoder-only transformers,'' in \emph{2024 IEEE/CVF
  Conference on Computer Vision and Pattern Recognition (CVPR)}.\hskip 1em plus
  0.5em minus 0.4em\relax IEEE, 2024. [Online]. Available:
  \url{https://arxiv.org/abs/2311.15475}
\BIBentrySTDinterwordspacing

\bibitem{Avetisyan2024}
\BIBentryALTinterwordspacing
A.~Avetisyan, C.~Xie, H.~Howard-Jenkins \emph{et~al.}, ``Scenescript:
  Reconstructing scenes with an autoregressive structured language model,'' in
  \emph{Computer Vision -- ECCV 2024}.\hskip 1em plus 0.5em minus 0.4em\relax
  Springer, 2024. [Online]. Available: \url{https://arxiv.org/abs/2403.13064}
\BIBentrySTDinterwordspacing

\bibitem{pixarusd2020}
\BIBentryALTinterwordspacing
{Pixar Animation Studios}, ``Introduction to universal scene description
  (usd),'' 2020. [Online]. Available:
  \url{https://graphics.pixar.com/usd/docs/}
\BIBentrySTDinterwordspacing

\bibitem{Pedlingham2025}
\BIBentryALTinterwordspacing
J.~Pedlingham, F.~Chaleon, C.~Aguilera, G.~Jones, A.~Martin, and
  T.~Van~Waeyenbergh, ``Combining the benefits of nodes and layers in a usd
  world,'' in \emph{Proceedings of the 2025 Digital Production Symposium}, ser.
  DigiPro '25.\hskip 1em plus 0.5em minus 0.4em\relax New York, NY, USA:
  Association for Computing Machinery, 2025. [Online]. Available:
  \url{https://doi.org/10.1145/3744199.3744628}
\BIBentrySTDinterwordspacing

\bibitem{Tran2023}
\BIBentryALTinterwordspacing
K.~Q. Tran, H.~Neeli, N.~V. Tsekos, and J.~D. Velazco-Garcia, ``Immersion into
  3d biomedical data via holographic ar interfaces based on the universal scene
  description (usd) standard,'' in \emph{2023 IEEE 23rd International
  Conference on Bioinformatics and Bioengineering (BIBE)}, 2023, pp. 354--358.
  [Online]. Available: \url{https://api.semanticscholar.org/CorpusID:267773694}
\BIBentrySTDinterwordspacing

\bibitem{Rombach2022}
\BIBentryALTinterwordspacing
R.~Rombach, A.~Blattmann, D.~Lorenz, P.~Esser, and B.~Ommer, ``High-resolution
  image synthesis with latent diffusion models,'' in \emph{2022 IEEE/CVF
  Conference on Computer Vision and Pattern Recognition (CVPR)}.\hskip 1em plus
  0.5em minus 0.4em\relax IEEE, 2022, pp. 10\,684--10\,695. [Online].
  Available: \url{https://api.semanticscholar.org/CorpusID:245335280}
\BIBentrySTDinterwordspacing

\bibitem{Casas2023}
\BIBentryALTinterwordspacing
L.~Casas and K.~Mitchell, ``Intermediated reality with an ai 3d printed
  character,'' in \emph{ACM SIGGRAPH 2023 Real-Time Live!}, ser. SIGGRAPH
  '23.\hskip 1em plus 0.5em minus 0.4em\relax New York, NY, USA: Association
  for Computing Machinery, 2023. [Online]. Available:
  \url{https://doi.org/10.1145/3588430.3597251}
\BIBentrySTDinterwordspacing

\bibitem{Casas2024}
\BIBentryALTinterwordspacing
L.~Casas, S.~Hannah, and K.~Mitchell, ``Moodflow: Orchestrating conversations
  with emotionally intelligent avatars in mixed reality,'' in \emph{2024 IEEE
  Conference on Virtual Reality and 3D User Interfaces Abstracts and Workshops
  (VRW)}, 2024, pp. 86--89. [Online]. Available:
  \url{https://doi.org/10.1109/VRW62533.2024.00021}
\BIBentrySTDinterwordspacing

\end{thebibliography}

\clearpage
\section*{About the Authors}

\noindent\textbf{Llogari Casas} is a computer scientist, engineer, and entrepreneur at Kaleidoscop Reality. He was chief executive officer of 3FINERY LTD from 2020 to 2025, a research fellow at Edinburgh Napier University from 2020 to 2024, and a lab associate at Disney Research, Los Angeles, in 2019. His research interests include mixed reality, avatars, computer graphics, artificial intelligence, and real-time interactive systems. Casas received a Ph.D. in computer graphics and augmented reality from Edinburgh Napier University, an M.Sc. in computer animation from Kingston University London, and a B.Sc. in computer science from Universitat Polit\`ecnica de Catalunya. He received the SCIE--BBVA Foundation Research Award in the young computer researcher category in 2021. Contact him at \url{https://www.llogaricasas.com}.
\par\bigskip

\noindent\textbf{Marc Lidon} is an AI and interactive software developer at Kaleidoscop Reality. He was previously a full-stack developer at Actium Digital. His interests include mixed reality systems, interactive graphics, conversational artificial intelligence, and accessibility for visually impaired users. Lidon holds a higher vocational diploma in web application development and is pursuing a specialization in artificial intelligence and big data. He is the author of four technical books on Unity 3D and Blender. Contact him at \url{https://marclidon.com}.
\par\bigskip

\noindent\textbf{Kenny Mitchell} is a Senior Software Engineer at Walt Disney Animation Studios at Burbank, CA and owner of Creative Cridhe at Loaningdale in Biggar, Scotland. His research interests include conversational AI, real-time generative AI, and Agentic Systems Engineering. Professor Mitchell received his PhD in computer graphics from Edinburgh Napier University. He is an IEEE Senior Member. Contact him at \url{https://farpeek.com/}.
\par\bigskip

\end{document}